\documentclass[fleqn,usenatbib]{mnras}

\usepackage{newtxtext,newtxmath}
\usepackage[T1]{fontenc}

\DeclareRobustCommand{\VAN}[3]{#2}
\let\VANthebibliography\thebibliography
\def\thebibliography{\DeclareRobustCommand{\VAN}[3]{##3}\VANthebibliography}

\usepackage{graphicx}	% Including figure files
\usepackage{amsmath}	% Advanced maths commands
\usepackage{xcolor} % For \textcolor
\usepackage{multirow} % For \multirow in tables

\usepackage{booktabs}   % for \toprule, \midrule, \cmidrule
\usepackage{multirow}   % if you want to keep the structure later
\usepackage{array}
\title[Star–gas misalignment in merger remnants]{Kinematic misalignment between the stars and gas in morphologically identified merger remnants: a MaNGA study of early-type galaxies in Stripe 82}

\author[Keshri et al.]{
Saili Keshri,$^{1,2}$\thanks{E-mail: saili.keshri@iiap.res.in (SK)}
Sudhanshu Barway,$^{1,2}$\thanks{E-mail: sudhanshu.barway@iiap.res.in (SB)} 
Gourab Giri$^{3}$ and Somak Raychaudhury$^{4,5}$
\\
$^{1}$Indian Institute of Astrophysics (IIA), II Block, Koramangala, Bengaluru 560 034, India\\
$^{2}$Department of Physics, Pondicherry University, R.V.Nagar, Kalapet, Puducherry, 605014, India\\
$^{3}$Istituto Nazionale di Astrofisica (INAF) – Istituto di Radioastronomia (IRA), via Gobetti 101, 40129 Bologna, Italy\\
$^{4}$Department of Physics, Ashoka University, Sonipat, Haryana, 131029, India\\
$^{5}$Inter-University Centre for Astronomy and Astrophysics, Post Bag 4, Ganeshkhind, Pune 411007, India\\}
\date{Accepted XXX. Received YYY; in original form ZZZ}

\pubyear{\the\year{}}

\begin{document}
\label{firstpage}
\pagerange{\pageref{firstpage}--\pageref{lastpage}}
\maketitle

\begin{abstract}
Morphologically identified merger remnants provide a unique opportunity to investigate the impact of galaxy mergers on the stellar and gas kinematics of early-type galaxies (ETGs). We present an SDSS-IV MaNGA integral-field spectroscopic (IFS) study of 53 merger remnants selected from the deep Stripe 82 imaging survey. Combining deep optical imaging with spatially resolved stellar and ionised-gas kinematics, we investigate the connection between merger features, star–gas kinematic (mis)alignment, star formation, and environment. We find that of the 53 ETGs, 42 have reliable position angle (PA) estimates, and 26 (62$\pm$8\%) show significant kinematic misalignment ($\Delta$PA $>30^{\circ}$). Comparing merger-feature lifetimes with misalignment timescales from cosmological simulations, we find comparable timescales ($\sim$1 Gyr for minor and $\sim$2.3 Gyr for major mergers), suggesting that misaligned gas acquired during mergers can persist throughout the lifetime of remnant features, potentially explaining the high fraction (62 ± 8\%) of merger remnants exhibiting star–gas kinematic misalignment. Shell galaxies constitute the largest subclass (30/42), with 19 (63$\pm$9\%) showing kinematic misalignment. Other features, including stellar streams and plumes, dust lanes, X-shaped structures, isophotal twisting, and disky isophotes, exhibit both aligned and misaligned kinematics, highlighting diverse merger histories and gas acquisition pathways. The galaxies span the star-forming, green valley, and quenched regions of the sSFR–$M_{*}$ plane, with the largest fraction being quenched, while most reside in intermediate-density environments. Our results show that combining deep optical imaging with IFS connects observable merger remnants with the kinematic signatures of past interactions, providing new constraints on the assembly history of ETGs.
\end{abstract}

\begin{keywords}
galaxies: formation -- galaxies: evolution -- galaxies: structure -- galaxies: interactions -- galaxies: elliptical and lenticular -- galaxies: kinematics and dynamics
\end{keywords}
%%%%%%%%%%%%%%%%%%%%%%%%%%%%%%%%%%%%%%%%%%%%%%%%%%
%%%%%%%%%%%%%%%%% BODY OF PAPER %%%%%%%%%%%%%%%%%%
\section{Introduction} \label{sec:intro}
Galaxies are classified into two broad subclasses: early-type galaxies (ETGs) and late-type galaxies (LTGs) \citep{Hubble92}. Elliptical and lenticular galaxies are known as ETGs. These systems are mostly located in the red sequence in an optical colour-magnitude diagram \citep{Baldry04}, and it is thought that star formation has largely ceased in these galaxies. This is because the system either lacks cold gas, or the cold gas funnelled into the remnant centre by a major merger may be quickly consumed in a starburst or destroyed by an active galactic nucleus (AGN) \citep{Barnes02}. Misalignment between star and gas rotation hints towards the origin and processing of accreted gas. This gas can come from either an internal process, such as stellar mass loss (stellar winds or supernova explosions), where the gas acquires the same dynamics as the stars \citep{Ristea22}, or external accretion of cold gas from filaments \citep{Chung12}, hot gas from the outer halo of the galaxy \citep{Lagos14, Lagos15} or accretion from mergers or interactions between gas-rich galaxies, which may cause the gas velocity field to be temporarily disturbed until the dynamical interaction is finished \citep{Bloom17}. However, gas cooling from the hot halo or smooth accretion from filaments is more continuous. Both accretion mechanisms can result in alignment or misalignment of stellar and gas rotation. If the externally acquired gas enters a galaxy with an arbitrary angular momentum, it causes a misalignment in the stellar and gas kinematics \citep{Bertola92, Bureau06}. This misalignment between stellar and gas kinematics is the crucial indicator of the influence of external processes \citep{Rubin94}. 

Several studies using integral field unit (IFU) data from MaNGA, SAMI, CALIFA, and ATLAS3D have reported misalignment between stellar and gas kinematics in galaxies \citep{Jin16, Bryant19, Ristea22, Zhou22, Zinchenko23}. \citet{Bryant19} presented a study of kinematic misalignment in the SAMI sample in terms of galaxy morphology, gas accretion, settling timescale, and environmental dependence. A recent study \citep{Keshri26} identified a kinematically misaligned S0 galaxy in a compact galaxy group using MUSE IFU data, where continuous gas accretion from a neighbouring galaxy drives changes in the gas angular momentum in the outer disk, resulting in a star-gas misalignment. \citet{Zhou22} have studied the global properties of 456 misaligned galaxies from MaNGA and proposed the possible origin of their misalignment. However, not all of these are ETGs, and they do not have as many classifications of different merger remnant features as identified by \citet{Giri23}. Long-slit spectroscopic studies have reported that $\approx$25\% ETGs exhibit star-gas kinematic misalignment \citep{Bertola92, Kuijken96}. This fraction increased significantly with the advent of integral-field spectroscopy. Using the ATLAS3D survey of 260 ETGs, \citet{Davis11} found that 36\% exhibit kinematic misalignment between the star and ionised-gas components, suggesting that the gas was mainly acquired through external processes. Similarly, using IFU observations of 1213 galaxies from the SAMI survey, \citet{Bryant19} reported a misalignment fraction of $\approx$45\% for ETGs. While these studies have established the prevalence of star-gas kinematic misalignment in ETGs, they have not explicitly examined how such misalignments are related to morphologically identified merger remnants.

Our work presents a dedicated spatially resolved kinematic follow-up of the morphologically classified merger remnant sample identified by \citet{Giri23} from the deep Stripe 82 imaging survey. We select the subset of ETGs with available MaNGA observations and investigate the stellar and ionised-gas kinematics of galaxies exhibiting a diverse range of merger remnant features, including shell, tidal tail, tidal fan, X-shaped structure, stellar streams and plumes, collisional ring, dust lane, etc. Rather than performing a broad statistical study of ETGs, this work focuses on a unique sample of galaxies with morphologically identified signatures of past merger activity, enabling us to examine the connection between remnant morphology and star-gas kinematic (mis)alignment. The structure of the paper is as follows. Section~\ref{sec:sample} describes the sample and data. Section~\ref{sec:analysis} presents the kinematic analysis. In Section~\ref{sec:results}, we present the results and discuss their implications in Section~\ref{sec:interpretation}, while Section~\ref{sec:summary} summarises our findings. Throughout this paper, we adopt a cosmology with H$_0 = 70$ $km$ $s^{-1}$ Mpc$^{-1}$, $\Omega_{\rm M}=0.3$, and $\Omega_{\Lambda}=0.7$.
%%%%%%%%%%%%%%%%%%%%%%%%%%%%%%%%%%%%%%%%%%%%%%%%%%%%%%%%%%%%%%%%%%%%%%%%%%%%%%%%%%%%%%%%%%%%%%%%%%%%%%%%%%%%%%%%%%%%%%
%%%%%%%%%%%%%%%%%%%%%%%%%%%%%%%%%%%%%%%%%%%%%%%%%%%%%%%%%%%%%%%%%%%%%%%%%%%%%%%%%%%%%%%%%%%%%%%%%%%%%%%%%%%%%%%%%%%%%%
\begin{table*}
\centering
\setlength{\tabcolsep}{3pt}
\small
\begin{tabular}{lccccccccl}
\hline
\textbf{Name} & \textbf{z} &
\textbf{log(M$_{*}$/M$_{\odot}$)} &
\textbf{log(SFR) (M$_{\odot}$ yr$^{-1}$)} &
$\mathbf{\Sigma}$ & \textbf{Merger type} &
\textbf{Stellar PA($^\circ$)} &
\textbf{Gas PA($^\circ$)} &
$\mathbf{\Delta}$ \textbf{PA ($^\circ$)} &
\textbf{Structure} \\
\hline
1-178823 & 0.0126 & 8.43 & -1.52 & -- & M & 261.0$\pm$6.8 & 309$\pm$0.5 & 48 & Shell, Dust lane \\

1-178824 & 0.0126 & 9.98 & -2.43 & -- & m & 332$\pm$9.8 & 300.0$\pm$0.5 & 32 & Shell, Disturbed galaxy \\

1-36890 & 0.0291 & 10.73 & -0.53 & IM & m & 328.0$\pm$14.8 & 193.0$\pm$0.5 & 135 & Shell, X-structure \\

1-37062 & 0.0248 & 10.18 & -0.20 & IM & M & 209$\pm$4.2 & 31.0$\pm$3.5 & 178 & Disturbed galaxy, Stellar stream \\

1-38166 & 0.0247 & 9.30 & -0.50 & IM & m & 185.0$\pm$17.2 & 40.0$\pm$0.8 & 145 & Collisional ring \\

1-36878 & 0.0232 & 10.57 & 0.20 & H & M &
225.5$\pm$2.2 & 224.0$\pm$1.2 & 1.5 & Disturbed galaxy, Dust lane, Stellar stream \\

1-26172 & 0.0275 & 10.57 & -0.21 & -- & m & 233.0$\pm$3.2 & 235.5$\pm$2.8 & 2.5 & Dust lane, Tidal fan \\

1-28715 & 0.0419 & 11.30 & -0.13 & -- & M & 173.0$\pm$6.2 & 207.5$\pm$0.5 & 34.5 & Shell, Tidal tail, Isophotal twisting \\

1-26587 & 0.0426 & 11.13 & 0.20 & -- & M & 169.0$\pm$2.8 & 355.5$\pm$0.5 & 173.5 & Stellar plumes, Disky isophote, Isophotal twisting \\

1-601579 & 0.0442 & 11.56 & -0.11 & H & m & 177.5$\pm$1.0 & 233.0$\pm$0.5 & 55.5 & X-structure \\

1-179227 & 0.048 & 11.35 & -0.91 & -- & m & 54.5$\pm$10.0 & 82.0$\pm$0.5 & 27.5 & Shell, Tidal fan \\

1-180012 & 0.031 & 10.74 & -1.1 & -- & M & 300.5$\pm$2.5 & 293.5$\pm$0.5 & 7 & Disky isophote \\

1-180080 & 0.030 & 10.56 & -0.74 & -- & m & 246.0$\pm$11.0 & 195.0$\pm$0.5 & 51 & Shell, Stellar plumes, X-structure\\

1-180749 & 0.0267 & 10.66 & -0.95 & -- & m & 250.0$\pm$4.0 & 295.5$\pm$0.5 & 45.5 & Shell \\

1-637021 & 0.0274 & 10.70 & -2.27 & -- & m & 226.0$\pm$10.0 & 163.0$\pm$0.5 & 63 & Shell \\

1-29599 & 0.0233 & 10.46 & -1.83 & -- & m & 236.5$\pm$4.0 & 251.0$\pm$0.8 & 14.5 & Shell \\

1-31432 & 0.0424 & 11.21 & -0.21 & IM & M & 267.0$\pm$4.2 & 163.0$\pm$0.5 & 104 & Shell, Stellar plumes, Dust lane \\

1-32701 & 0.0417 & 11.06 & -0.43 & H & M & 237.5$\pm$3.0 & 262.5$\pm$0.5 & 25 & Shell, Isophotal twisting, Dust lane \\

1-32696 & 0.0452 & 11.12 & -1.88 & H & M & 187.5$\pm$1.5 & 163.5$\pm$0.5 & 24 & Shell, Isophotal twisting \\

1-32786 & 0.0421 & 10.98 & 0.05 & IM & m & 219.0$\pm$1.8 & 216$\pm$0.5 & 3 & Shell, Dust lane \\

1-32633 & 0.0440 & 11.00 & -1.81 & IM & m & 17.0$\pm$3.0 & 39.5$\pm$0.5 & 22.5 & Stellar plumes \\

1-37791 & 0.0253 & 10.56 & -0.26 & IM & m & 242.0$\pm$3.0 & 265.5$\pm$0.5 & 23.5 & Shell \\

1-38012 & 0.0214 & 9.06 & -0.39 & IM & m & 242.5$\pm$11.0 & 190.5$\pm$29.0 & 52.0 & Shell \\

1-35334 & 0.0223 & 9.94 & -0.37 & IM & M & 16.5$\pm$8.0 & 121.5$\pm$0.5 & 105 & Disky isophote \\

1-35937 & 0.0406 & 11.13 & -0.67 & -- & M & 275$\pm$10.5 & 326.5$\pm$0.5 & 51.5 & Shell, Dust lane \\

1-36266 & 0.0415 & 11.14 & -1.28 & L & m & 10.5$\pm$3.0 & 11.5$\pm$0.5 & 1.5 & Shell \\

1-36392 & 0.0200 & 10.32 & -0.21 & IM & m & 40.5$\pm$3.5 & 34.0$\pm$3.25 & 6.5 & Shell, Stellar stream \\

1-37068 & 0.0247 & 10.37 & -0.46 & IM & m & 26.5$\pm$5.2 & 202$\pm$4.2 & 175.5 & Shell, Disturbed galaxy \\

1-603965 & 0.0386 & 11.36 & -0.69 & H & M & 173.5$\pm$6.2 & 167.0 $\pm$0.5 & 6.5 & Shell, Isophotal twisting \\

1-37727 & 0.0282 & 10.54 & 0.26 & IM & M & 293.5$\pm$2.2 & 309.5$\pm$1.0 & 16  & Shell, Disturbed galaxy, Dust lane, Stellar stream \\

1-603996 & 0.0376 & 11.25 & -0.54 & H & R & 235.5$\pm$5.0 & 106.0$\pm$0.5 & 129.5 & Relaxed \\

1-38062 & 0.0231 & 10.05 & 0.11 & IM & m & 325.5$\pm$5.2 & 294.5$\pm$8.0 & 31.0 & Shell \\

1-38293 & 0.0388 & -- & -- & H & m & 263.5$\pm$4.5 & 344.0$\pm$0.5 & 80.5 & Shell \\

1-38167 & 0.0242 & 10.80 & -0.50 & IM & M & 279.5$\pm$2.5 & 192.0$\pm$0.5 & 87.5 & Shell, Disky isophote, Dust lane, Stellar streams \\

1-229012 & 0.0402 & 11.00 & -0.42 & IM & M & 162.0$\pm$2.2 & 1.5$\pm$0.5 & 160.5 & Disky isophote \\

1-36903 & 0.0454 & 11.08 & -0.95 & IM & m & 100.5$\pm$2.5 & 68.0$\pm$0.5 & 32.5 & Shell \\

1-29799 & 0.0452 & 10.57 & 0.27 & -- & m & 192.5$\pm$6.8 & 192.5$\pm$3.8 & 0 & Shell, Tidal fan, Dust lane \\

1-38463 & 0.0227 & 10.35 & -1.14 & IM & m & 303.5$\pm$2.8 & 178.5$\pm$0.5 & 125.0 & Shell, Stellar plumes \\

1-35816 & 0.0418 & 11.11 & -0.26 & IM & m & 9.5$\pm$11.0 & 163.5$\pm$0.5 & 154 & Shell, Stellar stream \\

1-35912 & 0.0415 & 10.93 & -0.06 & IM & M & 129.5$\pm$5.0 & 178.5$\pm$0.5 & 49 & Shell, Isophotal twisting \\

1-106664 & 0.0325 & 10.18 & 0.75 & -- & M & 67.5$\pm$13.5 & 30.0$\pm$5.2 & 37.5 & Shell, Disky isophote \\

1-37754 & 0.0393 & 10.95 & -0.19 & IM & m & 108.5$\pm$16.5 & 167 $\pm$0.5 & 58.5 & X-structure \\

\hline
\end{tabular}
\caption{Physical properties and kinematic measurements of the 42 galaxies with reliable PA measurements from the MaNGA-53 sample. The columns list the MaNGA identification number, redshift, stellar mass, star formation rate, local environmental density (L: low; IM: intermediate; H: high), merger classification (M: major merger; m: minor merger; R: relaxed) adopted from \citet{Giri23}, stellar and H$\alpha$ kinematic position angles (PAs), the stellar--gas PA offset, and the identified merger-remnant features.}
\label{tab:info}
\end{table*}
%%%%%
%%%%%
\section{Data and Sample} \label{sec:sample}
We construct the ETG sample used in this work through three successive steps: morphological selection of merger remnants, SED-based physical characterisation, and availability of IFU data. The study by \citet{Giri23} used deep imaging from the SDSS Stripe 82 survey \citep{Fliri16} to identify low-surface-brightness tidal features in nearby ETGs. The ETG morphologies were initially adopted from the Galaxy Zoo 2 Stripe 82 coadded depth catalogues \citep{Willett13}. However, due to several morphological misclassifications, the authors refined and verified the ETG classifications through visual inspection and unsharp masking analysis. Their sample contains 202 ETGs with 11 detected merger remnant features attributed to galaxy mergers and interactions. We selected nearby ETGs with $z\leq0.05$, and sourced their location, redshift, and other key information from the SDSS metadata for Galaxy Zoo 2 \footnote{\url{https://data.galaxyzoo.org/##section-7}}. These galaxies also follow the classification proposed by \citet{Duc15}. Based on the merger classification, \citet{Giri23} distributed their ETG sample into these primary sub-classes, which are as follows: 1) Relaxed early-type (R), 2) Recent major merger (M), 3) Recent minor merger (m), and 4) Ongoing interaction (I).

To obtain the stellar mass (M$_{*}$) and star formation rate (SFR) of the sample ETGs, we used the GALEX-SDSS-WISE LEGACY (GSWLC-X2) catalogue \citep{Salim16, Salim18}. The GSWLC-X2 catalogue combines ultraviolet (UV) data from GALEX, optical data from SDSS, and infrared (IR) data from the WISE all-sky survey to model the spectral energy distribution (SED) and uses the stellar population synthesis technique to model the SED. The catalogue covers 90\% of SDSS galaxies below a redshift of 0.3. It also uses flexible dust attenuation laws and emission-line corrections while performing SED modelling, since we know that incorrect measurements of SFR and M$_{*}$ will lead to the wrong identification of galaxies. We estimated the specific SFR (hereafter sSFR) and following \citet{Salim14}, we divided the sample ETGs into three sub-classes: 
\begin{itemize}
\item Star-forming (SF): log sSFR  $\geq$ -10.8 
\item Green Valley (GV): -11.8 $<$ log sSFR $<$ -10.8 
\item Quenched (Q): log sSFR $\leq$ -11.8.
\end{itemize}

We cross-matched the \citet{Giri23} sample with the GSWLC-X2 catalogue and found 186 ETGs (hereafter, G23 sample) within five arcseconds of separation.

To study the kinematics of the merger remnants, we cross-matched the \citet{Giri23} sample (202 galaxies) with the MaNGA Catalogue and found 53 ETGs in MaNGA. We named the sample of these 53 ETGs the MaNGA-53 sample, a sub-sample of G23. All the ETGs in the MaNGA-53 sample (except for two, which are classified as relaxed galaxies) are classified as merger remnants by \citet{Giri23}, and each galaxy contains several remnant features.

The stellar and gas kinematics of the MaNGA-53 sample were obtained using data cubes from the MaNGA survey \citep{Bundy15}. MaNGA is an SDSS-IV integral field spectroscopy survey of around 10,000 galaxies in the redshift range of 0.01 $<$ z $<$ 0.15 \citep{Bundy15, Drory15, Yan16, Wake17}. These data are collected from the Astrophysical Research Consortium (ARC) 2.5m telescope. MaNGA employed 17 hexagonal fibre bundle IFUs of diameters ranging from 12.5" to 32.5", based on the number of fibres. The 3$^{\circ}$ field of view of the telescope focal plane is covered by these 17 IFUs. The observation covers a wavelength range of  3600–10300\AA\, with a spectral resolving power of R$\sim$2000. The data were released as part of the SDSS Data Release 17 (DR 17; \citet{Abdurrouf22}). We cross-matched the MaNGA-53 sample with the GSWLC-X2 catalogue and found the M$_{*}$ and SFR for 51 ETGs. 

The MaNGA-53 sample provides a unique opportunity to study galaxies with morphologically identified merger remnants from deep imaging data. Since the sample is constructed by cross-matching the morphologically identified merger remnants of \citet{Giri23} with the MaNGA survey, it is not statistically representative of the overall population of ETG merger remnants. Furthermore, reliable star-gas kinematic measurements could be obtained for a fraction of MaNGA-53 sample, primarily because of the requirement for a better signal-to-noise ratio (S/N), sufficiently strong ionised-gas emission, and reliable kinematic position angles.
%%%
%%%
\begin{figure*}
    \centering
    \includegraphics[width=13cm, height=12cm]{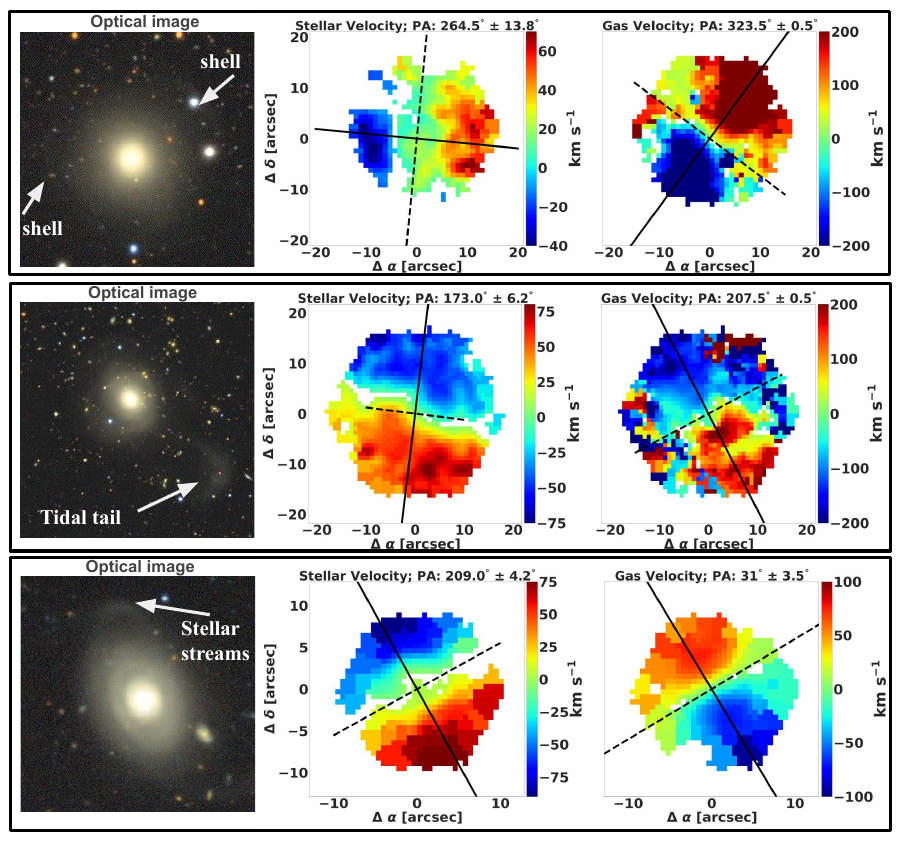}
    \caption{Examples of the stellar and ionised-gas kinematic PA measurements for representative merger remnant features in the MaNGA-53 sample. Each row shows (from left to right) the DECaLS DR10 colour-composite image, the stellar velocity map, and the H$\alpha$ velocity map. The solid black line denotes the best-fitting kinematic PA, while the dashed line indicates the corresponding zero-velocity line. Representative examples are shown for (top) shell galaxy (MaNGA 1-35937), (middle) tidal-tail galaxy (MaNGA 1-28715), and (bottom) galaxy with stellar streams (MaNGA 1-37062). North is up, and east is to the left.}
    \label{fig:Manga_maps}
\end{figure*}
%%%%%%%%%%%%%%%%%%%%%%%%%%%%%%%%%%%%%%%%%%%%%%%%%%%%%%%%%%%%%%%%%%%%%%%%%%%%%%%%%%%%%%%%%%%%%%%%%%%%%%%%%%%%%%%%%%%%%%
%%%%%%%%%%%%%%%%%%%%%%%%%%%%%%%%%%%%%%%%%%%%%%%%%%%%%%%%%%%%%%%%%%%%%%%%%%%%%%%%%%%%%%%%%%%%%%%%%%%%%%%%%%%%%%%%%%%%%%

\section{Analysis}\label{sec:analysis}
We used MARVIN, a software tool designed to access and visualise MaNGA data \citep{Cherinka19}, and to retrieve the stellar and gas (H$\alpha$) kinematic maps for our MaNGA-53 sample. We analysed these maps to study the misalignment between stellar and gas kinematics. These maps are produced by a dedicated data analysis pipeline (DAP) \citep{Westfall19, Belfiore19, Cherinka19}, which includes the stellar and emission-line kinematic maps as primary outputs. It makes use of the pPXF \citep{Cappellari04, Cappellari17} code by binning spectra to a S/N $\sim$ 10 using the Voronoi binning algorithm (VOR10). To measure the stellar and gas rotation position angle (PA) from these maps, we used FIT\_KINEMATIC\_PA code by \citet{Krajnovic06}. Appendix C of \citet{Krajnovic06} describes a detailed methodology of the fitting procedure. We used an S/N cut for PA measurement by considering the signals above an S/N value of 5 to achieve a good fit. We also exclude the fit results in which the uncertainty in either stellar or gas PA is $>$30\textdegree, similar to \citet{Raimundo23}, and confirm the good fit after visual inspection of all the stellar and gas velocity maps. Following these criteria, the MaNGA-53 sample comprises 42 ETGs with well-fitted kinematic PA. In Fig~\ref{fig:Manga_maps}, we present a DECaLS DR10 colour-composite image of galaxies (1st column), alongside the stellar velocity maps (2nd column) and gas velocity maps (3rd column) highlighting key merger remnant features of the ETGs in our sample. Additionally, we employed the Baldwin-Phillips-Terlevich (BPT) diagnostic diagrams \citep{Baldwin81} to investigate the dominant ionisation mechanisms of the galaxies in our sample. The BPT classification was performed on a spaxel-by-spaxel basis using the [O\,{\sc iii}]~$\lambda5007$/H$\beta$ and [N\,{\sc ii}]~$\lambda6583$/H$\alpha$ emission-line ratios. Reliable BPT classifications were obtained for only 21 galaxies, as the remaining systems exhibit weak or undetected emission lines or measurements below the adopted S/N threshold. Of the classified galaxies, 12 are identified as LINERs and the remaining nine as SF galaxies. Throughout this paper, we use the BPT classification as complementary information to the star-gas kinematic analysis and discuss it only where it provides additional insight into the nature of individual merger remnant classes.

Next, we measure the PA offsets and misalignment angle for stellar and gas kinematics. The stellar and gas PAs of our sample galaxies are presented in Table~\ref{tab:info}. In this work, we defined the PA as the anticlockwise angle from the north towards the maximum value of the receding side of the rotation velocity (corresponding to the redshifted side of the velocity). We measured the PA offsets from the difference in these fitted stellar and gas velocity PAs. It is calculated as $\Delta PA$ = $\left|PA_{stellar}-PA_{gas}\right|$ and is folded into 0-180\textdegree. All the stellar and gas velocity maps with fitted PAs were examined visually to assess the reliability of the fitted PAs and we also excluded galaxies with large uncertainties ($>30^\circ$).

To compare our results with previous studies and to set a robust lower limit on the importance of externally accreted material, we classify galaxies with PA offsets of less than 30\textdegree\, as aligned and those with PA offsets greater than 30\textdegree\, as misaligned. This threshold is widely adopted in the literature to distinguish between internally aligned systems and externally accreted gas components \citep{Davis11, Lagos15, Davis16, Bryant19}. Based on this classification, we find that $\mathbf{38\pm7}$\% of ETGs show aligned stellar and gas kinematics, while ($62\pm8$\%) show misaligned stellar and gas kinematics, with uncertainties corresponding to 68\% binomial confidence intervals following \citet{Cameron2011}. These fractions are based on the subset of 42 galaxies with reliable kinematic PA measurements. We caution that, unlike the full sample and the shell subclass, individual remnant-feature subsamples are too small ($n = 3$-$11$) to support meaningful binomial uncertainty estimates, and we do not quote confidence intervals for these subclasses. 
% %%%
% %%%
\begin{table*}
    \centering
    \begin{tabular}{l c c c c c r}
        \hline 
         & \multicolumn{3}{c}{sSFR-M$_{*}$ Plane} & \multicolumn{3}{c}{Environment} \\
         \cmidrule(lr){2-4} 
         \cmidrule(lr){5-7}
         Structure & SF & GV & Q & Low & IM & High\\
         & 15 & 14 & 22 & 2 & 28 & 9 \\
         \hline
         Shell & 10(29.4\%) & 11(32.4\%) & 13(38.2\%) & 2(8\%) & 18(72\%) & 5(20\%) \\
         \hline
         Tidal tail & -- & -- & 3(100\%) & -- & 2(100\%) & -- \\
         \hline
         Tidal fan & 1(50\%)  & 1(50\%) & -- & --  & -- & -- \\
         \hline
         Collisional ring & 1(50\%) & -- & 1(50\%) & -- & 1(50\%) & 1(50\%)\\
         \hline
         X-structures & 1(14.3\%) & 5(71.4\%) & 1(14.3\%) & -- & 5(83.3\%) & 1(16.7\%) \\    
         \hline
         Stellar streams and plumes & 4(36.4\%) & 4(36.4\%) & 3(27.3\%) & --- & 8(88.9\%) & 1(11.1\%) \\
         \hline
         Disky/Boxy isophote  & 1(16.7\%) & 1(16.7\%) & 4(66.7\%) & -- & 3(100\%) & -- \\
         \hline
         Isophotal twisting & -- & 2(28.6\%) & 5(71.4\%) & -- & 2(40\%) & 3(60\%) \\
         \hline
         Disturbed galaxy & 4(80\%) & -- & 1(20\%) & -- & 3(75\%) & 1(25\%) \\
         \hline
         Dust lane & 4(40\%) & 4(40\%) & 2(20\%) & 1(14.3\%) & 4(57.1\%) & 2(28.6\%) \\
         \hline
    \end{tabular}
    \caption{Distribution of morphologically identified merger remnant features in ETGs across different regions of the sSFR–M$_{*}$ plane (SF: star-forming, GV: green valley, Q: quenched) and across environmental density regimes (low, intermediate, and high). All the merger features are identified by \citet{Giri23}. The numbers outside the parentheses represent the number of ETGs in our MaNGA-53 sample exhibiting a given feature, while the percentages indicate their fraction within that structure category. The total number of ETGs in each region is given in the header row.}
    \label{tab:mer_struc_sSFR}
\end{table*}
%%%
%%%
\begin{figure}
    \centering
    \includegraphics[width=\columnwidth]{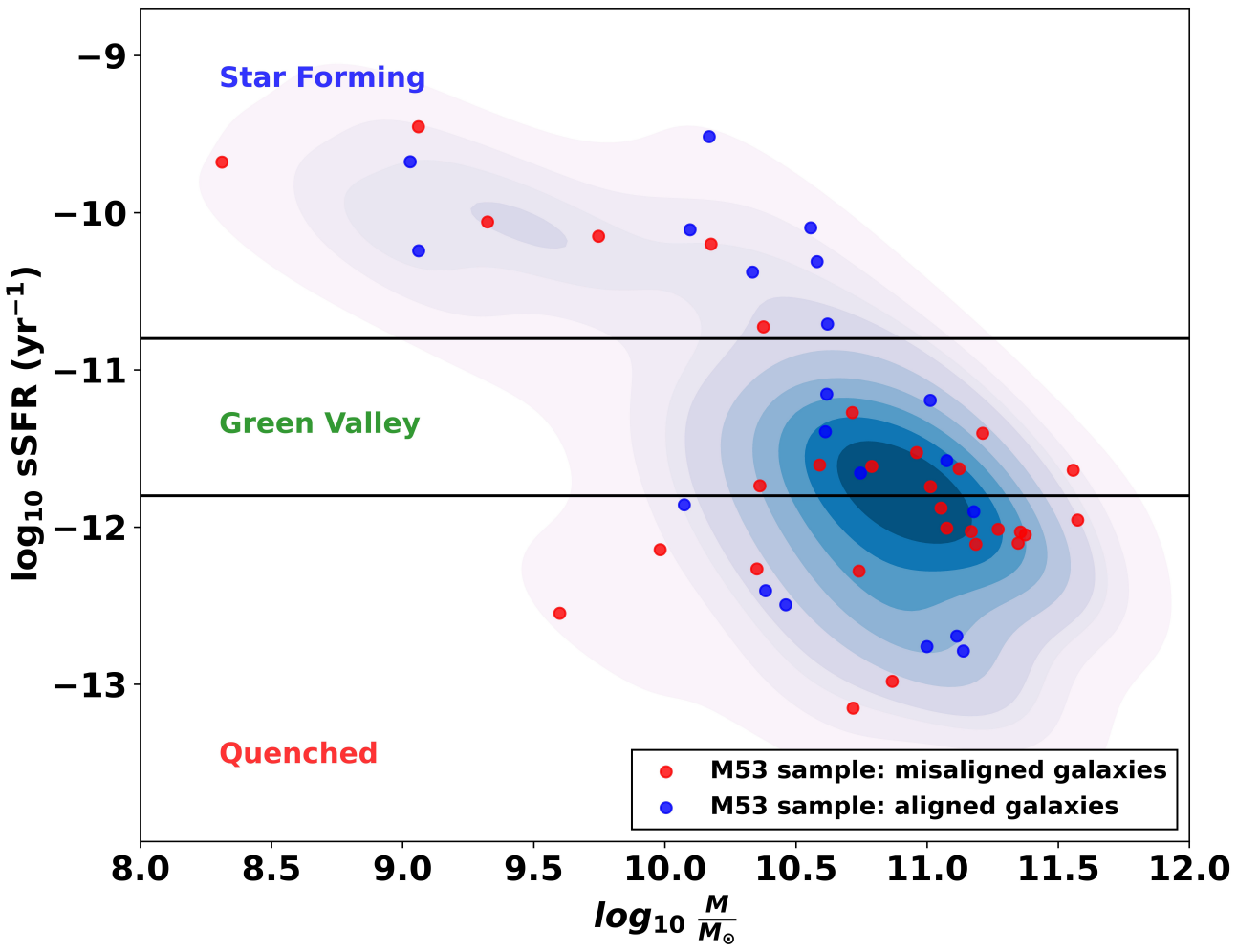}
    \caption{Distribution of the G23 and MaNGA-53 samples on the sSFR-M$_{*}$ plane. The contours represent the parent G23 sample, while the blue and red points correspond to aligned and misaligned galaxies in the MaNGA-53 sample, respectively. The horizontal lines indicate the boundaries between the star-forming, green valley, and quenched populations following \citet{Salim14}.}
    \label{fig:sSFR}
\end{figure}
%%%%%%%%%%%%%%%%%%%%%%%%%%%%%%%%%%%%%%%%%%%%%%%%%%%%%%%%%%%%%%%%%%%%%%%%%%%%%%%%%%%%%%%%%%%%%%%%%%%%%%%%%%%%%%%%%%%%%%
%%%%%%%%%%%%%%%%%%%%%%%%%%%%%%%%%%%%%%%%%%%%%%%%%%%%%%%%%%%%%%%%%%%%%%%%%%%%%%%%%%%%%%%%%%%%%%%%%%%%%%%%%%%%%%%%%%%%%%

\section{Results and Discussions}\label{sec:results}

\subsection{sSFR-Stellar mass plane} \label{sec:sSFR}

We have determined the sSFR as described in Sec.\ref{sec:sample} and classified ETGs into three categories: SF, GV, and Q, as shown in Fig~\ref{fig:sSFR}. The total number of ETGs in each category is listed in Table \ref{tab:mer_struc_sSFR}. In the MaNGA-53 sample, 15 ETGs fall into the SF category, 14 in GV, and 22 ETGs in the Q region. For the G23 sample, 41 ETGs are classified as SF, 62 as GV, and 83 ETGs as Q. We note that a significant number of ETGs are found in the SF region; however, this may partly reflect the selection of galaxies with detectable emission lines required for kinematic analysis. Table \ref{tab:mer_struc_sSFR} also highlights remnant structures across the three categories. We found that shells are the dominant feature, indicating that ETGs with shell structures are found in all three categories. Additionally, many ETGs in the GV exhibit X-shaped structures. These findings will be discussed in more detail in Sec. \ref{sec:remnant_features}.

We also classified the ETGs by merger type. We find that G23 has more galaxies with minor mergers than major merger galaxies \citep{Giri23}. This reflects the larger number of minor merger systems in MaNGA-53 sample across all three categories presented in Table \ref{tab:mer_type_sSFR}. For the MaNGA-53 sample, we find that quenched ETGs experienced both major and minor mergers. In contrast, ETGs in the GV and SF regions generally underwent minor mergers at a high frequency (see Table \ref{tab:mer_type_sSFR}). Given the relatively small number of galaxies in each sub-category, these trends should be interpreted with caution.
%%%%%%
%%%%%%
\subsection{Environmental Density} \label{subsec:envn_density}
\begin{figure}
    \centering
    \includegraphics[width=\columnwidth]{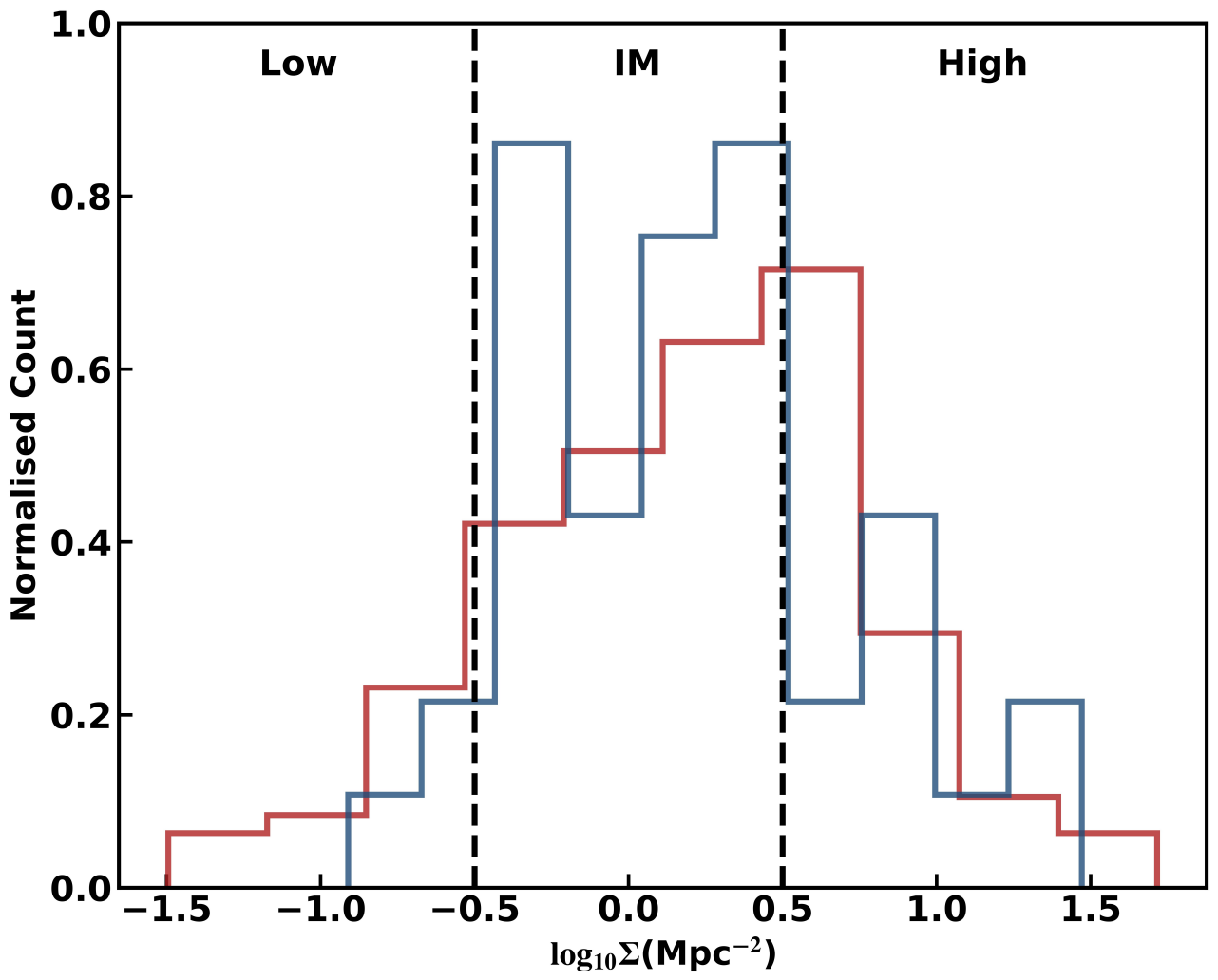}
    \caption{Distribution of the local galaxy surface density, $\log \Sigma$, for the G23 and MaNGA-53 samples. The red histogram represents the parent G23 sample, while the blue histogram shows the MaNGA-53 sample. The vertical dashed lines separate the low-, intermediate-, and high-density environments following \citet{Baldry06}.} 
    \label{fig:envn}
\end{figure}

In this section, we explore the environmental characteristics of ETGs. To determine the environmental density, we used the local surface density of galaxies as given by \citet{Baldry06}. The environmental density around each galaxy is defined as $\Sigma_{N} = \frac{N}{\pi d_N^2}$, where $d_{N}$ is the projected distance to the $N$th nearest neighbour within the redshift range of $\pm\Delta$$z$ $c = $ 1000 $km$ $s^{-1}$ and $N$ is the number of galaxies inside the area ${\pi d_N^2}$. The average environmental density ($\Sigma_{N}$) for the fourth and fifth nearest neighbours has been determined. We have the local environmental density information for only 148 ETGs in the G23 sample, of which 39 are present in our MaNGA-53 sample. Both samples are further divided into 
\begin{itemize}
    \item low-density: log $\Sigma$($\mathrm{Mpc}^{-2}$) $\leq$ -0.5
    \item intermediate (IM) density: -0.5 $<$ log $\Sigma$($\mathrm{Mpc}^{-2}$) $<$ 0.5
    \item high-density: log $\Sigma$($\mathrm{Mpc}^{-2}$) $\geq$ 0.5
\end{itemize}
Fig~\ref{fig:envn} presents the log $\Sigma$ histogram for both samples. For the MaNGA-53 sample, only 2 and 9 ETGs are found in the low-density and high-density environments, respectively, whereas the majority of ETGs (28) are in the IM-density environment. This reflects the fact that the parent G23 sample is also dominated by galaxies in IM-density environments. For the G23 sample, 19 and 46 ETGs are in the low-density and high-density environments, respectively, whereas 83 ETGs are in IM-density environments. 
%%%
%%%
\begin{table*}
    \centering
    \begin{tabular}{l c c c c c r}
        \hline
         & \multicolumn{3}{c}{sSFR-M$_{*}$ Plane} & \multicolumn{3}{c}{Environment} \\
         \cmidrule(lr){2-4} 
         \cmidrule(lr){5-7}
         Merger type & SF & GV & Q & Low & IM & High \\
         & 15 & 14 & 22 & 2 & 28 & 9 \\
         \hline
         Major & 5(33.3\%) & 4(28.6\%) & 9(40.9\%) & 1(50\%) & 8(28.6\%) & 4(44.4\%) \\
         Minor & 9(60\%) & 10(71.4\%) & 12(54.5\%) & 1(50\%) & 19(67.9\%) & 4(44.4\%) \\
         Relaxed & 1(6.7\%) & -- & 1(4.5\%) & -- & 1(3.6\%) & 1(11.1\%) \\
         \hline
    \end{tabular}
    \caption{Distribution of merger classifications in MaNGA-53 sample across different regions of the sSFR–M$_*$ plane: star-forming (SF), green valley (GV), and quenched (Q); and across different environmental density regimes (low, intermediate, and high). Merger classifications (major, minor, and relaxed) are adopted from \citet{Giri23}. The MaNGA-53 sample contains no galaxies classified as ongoing interactions. The numbers in each cell indicate the number of galaxies in our MaNGA-53 sample, while the percentages represent the fraction relative to the total number of ETGs in that region. The total number of ETGs in each category is listed in the header row.}
    \label{tab:mer_type_sSFR}
\end{table*}

We have also investigated the presence of remnant structures in various regions, as shown in Table \ref{tab:mer_struc_sSFR}. We emphasise that the apparent prevalence of merger features in IM-density environments largely follows the overall distribution of the sample and does not necessarily imply an excess relative to other environments. Since shell structures dominate the G23 and MaNGA-53 samples, we observe that a large number of shell galaxies are located in IM-density environments, with some also found in high-density environments. Similarly, many ETGs exhibiting X-structures, stellar streams and plumes are situated in IM-density environments. We classified the ETGs by overall merger type, as shown in Table \ref{tab:mer_type_sSFR}. We find that ETGs in IM-density regions are dominated by galaxies that have undergone minor mergers, whereas for low and high-density regions, we find that there is an equal number of galaxies with major and minor mergers. Additionally, relaxed galaxies are scarce across all three environments. Given the limited number of galaxies in some environmental bins, these trends should be interpreted with caution.
%%%%%%
%%%%%%
\subsection{Remnant features and Kinematic rotation angle}\label{sec:remnant_features}

Here, we present a detailed analysis of the stellar and gas kinematics in various merger remnant features of a sample of nearby ETGs in a targeted sample of morphologically identified merger remnants using SDSS-IV MaNGA data. By examining the kinematic properties of both the stellar and gas components, we aim to extract further insights into the formation and evolutionary processes of these ETGs. For example, kinematic misalignment between the stars and gas is a key indicator of external processes influencing these galaxies \citep{Rubin94}. The externally acquired gas enters the galaxy with non-planar angular momentum, resulting in a misalignment between the bulk rotation of the stars and the gas components \citep{Bertola92, Bureau06}. Accreted gas can lead to shocks and turbulence and induce star formation \citep{Pizzella04}. Galaxy interactions and mergers can also lead to the formation of kinematically decoupled cores, where the inner and outer regions of the galaxy have different rotation patterns \citep{McDermid07}. To investigate the effect of mergers on kinematics, we use the MaNGA-53 sample, a subset of the G23 sample. In the relevant sections, we briefly discuss the properties of merger remnants. We refer the reader to \citet{Giri23} for a more detailed discussion of the merger remnants. 

The primary result of this analysis is that a substantial fraction of morphologically identified merger remnants show star-gas kinematic misalignment, highlighting the diversity of their post-merger dynamical evolution. The coexistence of aligned and misaligned configurations suggests that the gaseous component does not necessarily settle into the angular-momentum plane of the stars following a merger. Instead, the observed kinematic configurations may reflect differences in the orbital geometry of the progenitor galaxies, the angular momentum of the gas involved in the merger, and the subsequent redistribution and settling of the gas within the remnant. Thus, the observed misalignment provides insight into how the merger geometry and subsequent gas dynamics influence the evolution of the gaseous component relative to the stellar body. Given the limited number of galaxies in several feature categories, we focus on robust trends and avoid overinterpreting small subsamples.
%%%%%%
%%%%%%
%%%%%%
%%%%%%
\subsubsection{Shell Galaxies}\label{sec:shell}
Shells are low surface brightness arc-like features extending to large galactocentric distances in galaxies. Deep imaging surveys have helped detect low surface brightness features in the faint outer regions of galaxies \citep{Arp96, Malin83, Atkinson13, Duc17}. Numerical and observational studies on shell galaxies have suggested that the shell structure forms via mergers, generally accretion between a primary and less massive companion galaxy, and the stars stripped from the accreted satellites form these shell structures \citep{Quinn84, Dupraz86, Hernquist88, Hernquist89, Pop17}. However, encounters of small satellites in almost radial orbits are required to produce stellar shells \citep{Quinn84}. Alternatively, massive galaxies form shells for a large range of impact parameters, as the orbital evolution and mass loss during mergers can lead to radialisation of stellar orbits, facilitating shell formation \citep{Hernquist92, Mancillas19, Pop18}. 

This study finds ETGs with shell features in the MaNGA-53 sample uniformly distributed in all the SF, GV, and Q regions. SF shell ETGs are interesting because of recent minor mergers involving gas-rich galaxies. Once the recently acquired gas is consumed, the galaxy will transform from SF to Q \citep{George17}. From the environment density estimation, we find that 18 shell ETGs are located in IM-density environment, consistent with the overall distribution of the sample. In contrast, five ETGs are in the high-density region, and only two ETGs are in the low-density region. Studies on shell galaxies have found that galaxies with shells are more common in isolated environments and small groups \citep{Malin83}. From the stellar and gas kinematic measurements, we could estimate the reliable kinematic PA for 30 shell ETGs and find that 11 of these 30 ETGs have aligned ($\Delta PA$ $<$ 30\textdegree) stellar and gas kinematics, whereas 19 ETGs have a misaligned configuration ($\Delta PA$ $>$ 30\textdegree). This corresponds to a misalignment fraction of $\sim63\pm9\%$, although the uncertainty remains significant given the sample size. Out of these misaligned ETGs, only four ETGs are in the SF region and three of them reside in the IM-density environment. This may indicate recent gas accretion in these systems. The shell galaxies with reliable BPT classifications exhibit both LINER-like and SF central ionisation.
%%%%%%
%%%%%%
\subsubsection{Stellar streams \& plumes}\label{sec:streams_plumes}
Stellar streams and plumes are formed by the tidal disruption of satellite galaxies during their accretion by larger galaxies \citep{Bullock05}. These features can also arise from major galactic mergers, where the stars and gas from the merging galaxies are redistributed. This redistribution results in luminous plumes, distorted arcs, or filamentary structures that typically persist for a few Gyr \citep{Paudel13, Duc15}. Unlike some remnant features, such as shells or tidal tails, these low-surface-brightness features often lack well-defined spatial structures \citep{Martinez23}.

We identify 11 ETGs in the MaNGA-53 sample with stellar streams and plumes, associated with both major and minor mergers. These ETGs are almost equally distributed across all three regions of the sSFR-$M_{*}$ plane. Eight ETGs are located in IM-density environments, while one (MaNGA 1-36878) resides in a high-density region; for the remaining systems, environmental information is not available. This distribution is consistent with the overall distribution of the sample. We find that seven ETGs exhibit star-gas kinematic misalignment ($\Delta PA > 30^\circ$), while four ETGs are kinematically aligned ($\Delta PA < 30^\circ$). 
%%%%%%
%%%%%%
\subsubsection{Dust lane}\label{sec:dust_lane}
The presence of dust lanes indicates gas accretion or past interactions and mergers in galaxies. Prominent central dust lanes in ETGs are often associated with gas-rich mergers \citep{Forbes91}. Both major and minor mergers can generate dust lanes, with central dust lanes typically linked to major mergers \citep{Tran01, Duc15}, while outer dust lanes are more commonly associated with minor mergers \citep{Neff15}.

In our study, we identify ten ETGs with central dust lanes. Of these, four are SF, four lie in the GV, and two are Q. Most of these systems are located in IM- and high-density environments, consistent with the overall distribution of the sample. From the kinematic analysis, we find that six ETGs exhibit aligned stellar and gas kinematics ($\Delta PA < 30^\circ$), while four ETGs show kinematic misalignment ($\Delta PA > 30^\circ$). 
%%%%%%
%%%%%%
\subsubsection{X-Structures}\label{sec:X-structure}
X-shaped structures are generally associated with minor mergers and are long-lived features with a typical lifetime of $\sim$1-2 Gyr \citep{Hernquist89, Mihos95}. They are commonly observed in S0 and early-type disk galaxies, where they may originate from the accretion of low-mass satellites followed by bar buckling instability \citep{Whitmore88, Portail15}. Such structures are often found in galaxies that have largely completed their star formation and entered a more passive evolutionary phase \citep{Bureau05}.

We identify seven ETGs with X-shaped structures in the MaNGA-53 sample. Five of these galaxies are located in the GV, while one galaxy each resides in the SF and Q regions of the sSFR-$M_{*}$ plane. The presence of X-structures in the GV is consistent with the idea that these systems represent an intermediate stage in galaxy evolution, although the present sample is too small to establish a firm statistical connection.

We were able to measure reliable stellar and gas kinematic PAs for four galaxies (MaNGA 1-180080, MaNGA 1-601579, MaNGA 1-36890, and 1-37754), all of which exhibit star-gas kinematic misalignment ($\Delta PA > 30\degr$). Five ETGs with X-shaped structures are located in IM-density environments, while one galaxy (MaNGA 1-601579) resides in a high-density environment. This distribution broadly follows that of the parent sample. Previous studies have suggested that minor mergers and fly-by interactions can stimulate the formation of X-shaped structures \citep{Mendez14}, making their presence in IM-density environments plausible. Among the five X-structure ETGs with reliable BPT classifications, four exhibit LINER-like nuclear emission, while one shows central SF ionisation.
%%%%%%
%%%%%%
\subsubsection{Isophotal twisting}\label{sec:isophotal_twisting}
Isophotal twisting refers to a systematic change in the PA of galaxy isophotes with radius. This feature is commonly associated with a non-axisymmetric or triaxial stellar distribution \citep{Gerhard83} and may also arise from the superposition of structural components with different orientations. In merger remnants, such twisting could reflect the redistribution of stellar orbits during the merger and, in some cases, may indicate that the remnant has not yet reached a fully relaxed dynamical configuration. Galaxies exhibiting isophotal twisting are often associated with major mergers, although they may also display a variety of merger-induced tidal features \citep{Giri23}.

We identify seven ETGs (MaNGA 1-26587, MaNGA 1-28715, MaNGA 1-32701, MaNGA 1-32696, MaNGA 1-35912, MaNGA 1-603965, and MaNGA 1-38486) with isophotal twisting. Most of these galaxies are quenched, with only two residing in the GV. The lack of significant gas dynamics in quenched systems may make twisted isophotes more readily identifiable \citep{Emsellem07}. Two galaxies are located in IM-density environments, while three reside in a high-density environment. Reliable stellar and gas kinematic PA measurements are available for six ETGs with isophotal twisting. Three galaxies (MaNGA 1-32701, MaNGA 1-32696, and MaNGA 1-603965) exhibit aligned stellar and gas kinematics, whereas three (MaNGA 1-26587, MaNGA 1-28715, and 1-35912) show kinematic misalignment. 
%%%%%%
%%%%%%
\subsubsection{Disky/Boxy isophote}\label{sec:isophote}
The presence of disky isophotes in ETGs is often associated with major mergers involving gas-rich disk galaxies \citep{Kaviraj10, Emsellem11}. Such isophotes are more commonly observed in low-mass elliptical and S0 galaxies \citep{Scorza95}.

We identify six ETGs (MaNGA 1-38167, MaNGA 1-229012, MaNGA 1-106664, MaNGA 1-180012, MaNGA 1-35334, and MaNGA 1-26587) with disky isophotes in the MaNGA-53 sample. Four of these galaxies are quenched, while one galaxy each resides in the SF (MaNGA 1-106664) and GV (MaNGA 1-180012) regions of the sSFR-$M_{*}$ plane. Most of these systems are located in IM-density environments. Reliable stellar and gas kinematic PA measurements are available for six ETGs. Only one galaxy (MaNGA 1-180012) exhibits aligned stellar and gas kinematics ($\Delta PA < 30\degr$), whereas the remaining five galaxies show kinematic misalignment ($\Delta PA > 30\degr$). Among the three disky-isophote ETGs with reliable BPT classifications, two exhibit LINER-like central ionisation, while one shows central SF ionisation.
%%%%%%
%%%%%%
\subsubsection{Disturbed galaxy}\label{sec:disturbed_galaxy}
Highly disturbed galaxies lack regular or symmetric morphological configurations and generally represent systems that have experienced recent major or minor mergers \citep{Ji14, Mancillas19}.

We identify five disturbed ETGs (MaNGA 1-178824, MaNGA 1-37062, MaNGA 1-37068, MaNGA 1-37727, and MaNGA 1-36878) in the MaNGA-53 sample. Four of these galaxies are SF, while one galaxy (MaNGA 1-178824) is quenched. Three galaxies reside in IM-density environments, and one (MaNGA 1-36878) is in a high-density environment. The predominance of SF galaxies in this class is consistent with disturbed morphologies tracing relatively recent mergers that can compress the gas and trigger star formation \citep{Tal09}.

Reliable stellar and gas kinematic PA measurements are available for all five ETGs. Two galaxies (MaNGA 1-37727 and MaNGA 1-36878) have aligned stellar and gas kinematics ($\Delta PA < 30\degr$), whereas the remaining three galaxies show kinematic misalignment ($\Delta PA > 30\degr$). Out of the three misaligned galaxies, two galaxies (MaNGA 1-37062 and MaNGA 1-37068) exhibit nearly counter-rotating stellar and gas components with $\Delta PA$ values of $178\degr$ and $176\degr$, respectively, and both are located in the SF region. Four of the five disturbed ETGs exhibit central SF ionisation, while the remaining galaxy shows LINER-like nuclear emission.
%%%%%%
%%%%%%
\subsubsection{Other Merger-related Features}\label{sec:other_features}
This category includes tidal tail, tidal fan, and collisional ring, all of which are well-established signatures of recent mergers. Although these features are represented by only a small number of galaxies in the MaNGA-53 sample, they provide complementary information on the diversity of merger remnants identified by \citet{Giri23}.
\paragraph*{Tidal tail.}
Tidal tails are long, extended structures produced either through tidal interactions with massive companions or during major and minor mergers involving dynamically cold, gas-rich disk galaxies \citep{Schombert90, Duc15}. We identify three ETGs with tidal tail, all of which are quenched. Two of these galaxies are located in IM-density environments. Reliable stellar and gas kinematic PA measurements are available for only one galaxy, which shows star-gas kinematic misalignment ($\Delta PA > 30\degr$). 
\paragraph*{Tidal fan.}
Tidal fans are broad stellar structures that are commonly produced during close encounters and can arise from both major and minor mergers, particularly in dry merger events \citep{Colina95, Combes95}. Three ETGs in the MaNGA-53 sample exhibit tidal fan features. One galaxy is located in the SF region, one in the GV, while the remaining galaxy lacks reliable sSFR information. Kinematic PA measurements are available for all three galaxies, and all of them have aligned stellar and gas kinematics.
\paragraph*{Collisional ring.}
Collisional ring galaxies form through nearly head-on encounters between galaxies, producing expanding ring-like structures as density waves propagate \citep{Lynds76, Bekki98, Renaud18}. We identify two ETGs with collisional ring features in the MaNGA-53 sample. One galaxy is SF, and the other is quenched. Only one galaxy has a reliable PA estimate, and it is kinematically misaligned.
%%%%%%
%%%%%%
\subsection{Merger remnant lifetimes and misalignment timescales}
\label{sec:lifetimes}

The average lifetime of the merger remnant features in the G23 sample is estimated by weighting the survival time of each feature by its observed frequency. Remnant features produced by minor mergers remain detectable for $\langle T \rangle_{\rm minor} \approx 1$ Gyr, whereas those produced by major mergers persist for $\langle T \rangle_{\rm major} \approx 2.3$ Gyr \citep{Giri23}. All galaxies in the MaNGA-53 sample therefore experienced their most recent detectable merger within the last $\sim$1-2.3 Gyr. Whether the gas acquired in that merger is still observed as misaligned depends on how $\langle T \rangle$ compares with the misalignment lifetime, $t_{\rm mis}$.

In the EAGLE simulation, the median lifetime of unstable misalignments is $\sim$0.5 Gyr, although a notable population remains misaligned for $\gtrsim$1 Gyr \citep{Baker25}. A study by \citet{Voort15} using FIRE (Feedback in Realistic Environments) cosmological ‘zoom-in’ simulations has shown that smooth accretion of misaligned gas (for example, from the tidal tail of a recent merger) can extend a misalignment timescale to $\gtrsim$2 Gyr. From the population decay of $\sim$2200 misaligned galaxies in the Horizon-AGN simulation at $z = 0.52$, \citet{Khim21} found a significant population with misalignment lifetimes of $\gtrsim$2 Gyr and a strong morphological dependence, with characteristic decay timescales of $\approx$2.3 Gyr for ETGs compared to $\approx$0.8 Gyr for LTGs.

These timescales are comparable to the lifetimes of the merger remnant features. For merger remnants of minor merger origin, $\langle T \rangle_{\rm minor}$ $\approx$ 1 Gyr is only about twice the EAGLE median misalignment lifetime and overlaps with its long-lived population, so the gas accreted through the merger can remain misaligned for a substantial amount of time over which the remnant features are observable. For merger remnants with major merger origin, $\langle T \rangle_{\rm major}$ $\approx$ 2.3 Gyr exceeds the EAGLE median, but it matches the characteristic misalignment decay timescale of ETGs ($\approx$2.3 Gyr; \citet{Khim21}) and the lifetime of misalignments sustained by accretion from tidal debris \citep{Voort15}. Since all galaxies in our sample are ETGs, misaligned gas acquired in the most recent merger is therefore expected to persist for a timescale comparable to that of the lifetime of merger remnant features. This naturally explains why a high fraction (62±8\%) of our morphologically identified merger remnants still show star-gas kinematic misalignment.

\section{Physical interpretation of star-gas kinematic misalignment in merger remnants}
\label{sec:interpretation}

The remnant classes discussed in Section~\ref{sec:remnant_features} arise from physically distinct encounters, ranging from the nearly radial accretion of low-mass satellites that produces shells to gas-rich interactions associated with dust lanes and recent mergers that leave disturbed morphologies. If the remnant morphology directly determined the star-gas kinematic configuration, the misaligned fractions are expected to differ between these classes. Instead, the fractions in the better-populated classes are comparable: 19 of 30 shell galaxies, seven of 11 galaxies with stellar streams and plumes, four of 10 with dust lanes, three of five disturbed galaxies, three of six with isophotal twisting and five of six with disky isophotes show star-gas kinematic misalignment. Since many galaxies host more than one feature, these subsamples are not independent, and their sizes do not allow a significant difference between classes to be established.

This suggests that the stellar debris and the ionised gas record different aspects of the same merger event. The morphology of the debris is governed mainly by the mass ratio and orbital configuration of the accreted stellar system \citep{Quinn84, Hernquist89, Pop17}. The star-gas kinematic configuration, by contrast, depends on whether the accreted system supplied gas, on the orientation of that gas's angular momentum relative to the stellar spin of the host, and on the time elapsed since its acquisition. A shell-forming encounter with a gas-poor satellite may therefore leave the pre-existing gas of the host and hence its alignment is largely unaffected, whereas a gas-rich companion on an inclined orbit can produce a misalignment irrespective of the stellar structures it leaves behind. Remnant morphology and star-gas misalignment are thus complementary diagnostics of a merger: the former constrains the mass ratio and orbit of the accreted stellar system, while the latter traces its gas content and angular-momentum geometry.

The timescale comparison in Section~\ref{sec:lifetimes} accounts for observability of persistent kinematic signatures in reasonable samples of post-merger galaxies. Two further factors favour the persistence of misaligned gas in our sample. First, the spheroidal potentials of ETGs exert weaker torques on inclined gas than those of disk galaxies, slowing its relaxation \citep{Davis16}. Second, ETGs convert their gas into stars with low efficiency \citep{Martig09, Davis14}, so the accreted gas is unlikely to be consumed before it settles. Shells, which dominate our sample, are among the longest-lived merger features \citep{Mancillas19}, and the misaligned fraction of shell galaxies (63\%) is consistent with accreted gas remaining unsettled for much of the time during which the shells remain detectable.

The distribution of $\Delta PA$ provides further information on the dynamical state of the gas. Among the misaligned galaxies, four ETGs have $\Delta PA > 150^{\circ}$, consistent with gas that has settled into a counter-rotating configuration, whereas 22 ETGs have intermediate offsets, indicating gas that is still relaxing towards a stable plane. The 16 kinematically aligned remnants ($\Delta PA < 30^{\circ}$) are likely to include several populations: galaxies whose ionised gas originates internally from stellar mass loss and therefore inherits the stellar rotation; mergers in which the accreted gas arrived on a nearly coplanar, prograde orbit; systems in which externally acquired gas has already settled into the stellar plane; and gas-poor mergers that produced tidal features without supplying new gas. The misaligned fraction is 65\% (11/17) for major-merger remnants and 42\% (10/24) for minor-merger remnants. The higher misaligned fraction in major-merger remnants compared to minor-merger remnants is qualitatively consistent with the longer visibility timescale of major-merger features ($\langle T \rangle_{\rm major} \approx 2.3$ Gyr compared to $\langle T \rangle_{\rm minor} \approx 1$ Gyr), which provides a longer timescale over which merger-acquired misaligned gas can remain observable.

The misaligned fraction of our sample ($62 \pm 8$\%) is higher than those reported for general ETG populations, 36\% in ATLAS$^{\rm 3D}$ \citep{Davis11} and 45\% in SAMI \citep{Bryant19}. Differences in sample selection and gas tracers prevent a direct comparison, but the higher fraction is consistent with the expectation that galaxies with visible signatures of recent mergers more frequently host recently acquired unsettled gas. We note that this fraction applies to remnants with detectable ionised-gas emission. Gas-poor remnants without a measurable gas PA are excluded from the analysis, so the value should not be interpreted as the misaligned fraction of all ETG merger remnants. Taken together, these results indicate that deep imaging and integral-field kinematics trace different, complementary stages and components of the merger history: the tidal features identify the stellar accretion event, while the star-gas kinematics reveal the fate of the gas involved in it.

\section{Summary}\label{sec:summary}
In this work, we investigated the stellar and ionised-gas kinematics of 53 morphologically identified ETG merger remnants selected from the deep Stripe 82 imaging survey using SDSS-IV MaNGA observations. By combining deep optical imaging with spatially resolved kinematics, we examined the connection between merger remnant morphology, star-gas kinematic (mis)alignment, star formation activity, and environment. Our results are summarised below.
\begin{itemize}
\item We find that 26 out of 42 ETGs (62$\pm$8\%) for which we have reliable PA estimates exhibit significant star-gas kinematic misalignment ($\Delta$PA $>30^{\circ}$), while the remaining galaxies show aligned stellar and gas rotation. The high incidence of kinematic misalignment is associated with past merger activity.

\item Shell galaxies constitute the largest morphological subclass, comprising 30 systems (71\% of the sample). Of these, 19 galaxies (63$\pm$9\%) exhibit star-gas kinematic misalignment. Stellar streams and plumes, dust lanes, X-shaped structures, isophotal twisting, disky isophotes, disturbed galaxies, and other merger-related features exhibit both aligned and misaligned star-gas kinematics, indicating a diversity of merger histories and subsequent gas accretion pathways.

\item The galaxies span the SF, GV, and Q regions of the sSFR-$M_{*}$ plane, with the largest fraction (43\%) belonging to the quenched population. Although a substantial fraction of the merger remnants are quenched, some retain ongoing star formation despite their early-type morphology. This indicates that star formation can coexist with the post-merger dynamical state. 

\item Most galaxies in the MaNGA-53 sample are located in IM-density environments, reflecting the underlying environmental distribution of the parent sample. 

\item We further investigate the connection between merger-remnant lifetimes and the persistence of gas misalignment. The estimated lifetimes of remnant features are $\sim$1 Gyr for minor mergers and $\sim$2.3 Gyr for major mergers, comparable to the misalignment timescales predicted for early-type galaxies in cosmological simulations. This suggests that gas acquired during a recent merger, potentially replenished by continued accretion from tidal debris, can remain misaligned over a substantial fraction of the period over which the associated remnant features remain observable. This provides a plausible explanation for the high fraction ($62\pm8\%$) of morphologically identified merger remnants in our sample that exhibit star–gas kinematic misalignment.
\end{itemize}

Larger samples of morphologically classified merger remnants, combined with deeper imaging surveys and higher-resolution IFU follow-up, will be needed to place more robust constraints on the origin of star-gas kinematic misalignment and its dependence on merger history, star formation, and environment. In particular, extending this approach to lower surface-brightness detection limits with upcoming deep imaging surveys should reveal a more complete census of merger remnant features and help establish whether the high misalignment fraction found here is a general property of morphologically selected remnants or specific to the shell-dominated ETG sample used in this work.

%%%%%%%%%%%%%%%%%%%%%%%%%%%%%%%%%%%%%%%%%%%%%%%%%%%%%%%%%%%%%%%%%%%%%%%%%%%%%%%%%%%%%%%%%%%%%%%%%%%%%%%%%%%%%%%%%%%%%%

\section{Acknowledgements}
We are grateful to the anonymous referee for the very helpful comments. This work made use of Astropy\footnote{\url{http://www.astropy.org}}: a community-developed core Python package and an ecosystem of tools and resources for astronomy \citep{Astropy13, Astropy18, Astropy22}. This project also uses the GSWLC catalogue. The construction of GSWLC was funded through NASA award NNX12AE06G. The Legacy Surveys consist of three individual and complementary projects: the Dark Energy Camera Legacy Survey (DECaLS; Proposal ID 2014B-0404; PIs: David Schlegel and Arjun Dey), the Beijing-Arizona Sky Survey (BASS; NOAO Prop. ID 2015A-0801; PIs: Zhou Xu and Xiaohui Fan), and the Mayall z-band Legacy Survey (MzLS; Prop. ID 2016A-0453; PI: Arjun Dey). DECaLS, BASS and MzLS together include data obtained, respectively, at the Blanco telescope, Cerro Tololo Inter-American Observatory, NSF’s NOIRLab; the Bok telescope, Steward Observatory, University of Arizona; and the Mayall telescope, Kitt Peak National Observatory, NOIRLab. Pipeline processing and analyses of the data were supported by NOIRLab and the Lawrence Berkeley National Laboratory (LBNL). The Legacy Surveys project is honored to be permitted to conduct astronomical research on I’oligam Du’ag (Kitt Peak), a mountain with particular significance to the Tohono O’odham Nation.
Funding for the Sloan Digital Sky Survey IV has been provided by the Alfred P. Sloan Foundation, the U.S. Department of Energy Office of Science, and the Participating Institutions. SDSS-IV acknowledges support and resources from the Center for High-Performance Computing at the University of Utah. The SDSS website is \url{www.sdss4.org}. SDSS-IV is managed by the Astrophysical Research Consortium for the Participating Institutions of the SDSS Collaboration including the Brazilian Participation Group, the Carnegie Institution for Science, Carnegie Mellon University, Center for Astrophysics | Harvard \& Smithsonian, the Chilean Participation Group, the French Participation Group, Instituto de Astrof\'isica de Canarias, The Johns Hopkins University, Kavli Institute for the Physics and Mathematics of the Universe (IPMU) / University of Tokyo, the Korean Participation Group, Lawrence Berkeley National Laboratory, Leibniz Institut f\"ur Astrophysik Potsdam (AIP),  Max-Planck-Institut f\"ur Astronomie (MPIA Heidelberg), Max-Planck-Institut f\"ur Astrophysik (MPA Garching), Max-Planck-Institut f\"ur Extraterrestrische Physik (MPE), National Astronomical Observatories of China, New Mexico State University, New York University, University of Notre Dame, Observat\'ario Nacional / MCTI, The Ohio State University, Pennsylvania State University, Shanghai Astronomical Observatory, United Kingdom Participation Group, Universidad Nacional Aut\'onoma de M\'exico, University of Arizona, University of Colorado Boulder, University of Oxford, University of Portsmouth, University of Utah, University of Virginia, University of Washington, University of Wisconsin, Vanderbilt University, and Yale University. This research made use of Marvin, a core Python package and web framework for MaNGA data, developed by Brian Cherinka, José Sánchez-Gallego, Brett Andrews, and Joel Brownstein \citep{brian_cherinka_2018_596700}. 
%%%%%%%%%%%%%%%%%%%%%%%%%%%%%%%%%%%%%%%%%%%%%%%%%%%%%%%%%%%%%%%%%%%%%%%%%%%%%%%%%%%%%%%%%%%%%%%%%%%%%%%%%%%%%%%%%%%%%%
%%%%%%%%%%%%%%%%%%%%%%%%%%%%%%%%%%%%%%%%%%%%%%%%%%%%%%%%%%%%%%%%%%%%%%%%%%%%%%%%%%%%%%%%%%%%%%%%%%%%%%%%%%%%%%%%%%%%%%

\section*{Data Availability}
All the data used in this study are publicly available. The catalogue of merger remnant classification of the sample galaxies is available in the online version of \citet{Giri23}.
%%%%%%%%%%%%%%%%%% REFERENCES %%%%%%%%%%%%%%%%%%
\bibliographystyle{mnras}
\bibliography{Reference} % if your bibtex file is called example.bib

% \appendix

% Don't change these lines
\bsp	% typesetting comment
\label{lastpage}

\end{document}